\documentclass{aa} 
\usepackage{color}
\usepackage[switch]{lineno} 
\usepackage{graphicx}
\usepackage{tabularx}

\usepackage{hyperref}
\hypersetup{colorlinks,linkcolor={blue},citecolor={blue},urlcolor={black}} 
\usepackage{rotating}
\usepackage{txfonts}
\usepackage{comment}
\usepackage{lscape}
\usepackage{threeparttable}
\usepackage{xcolor}
\usepackage{subfigure}
\usepackage{float}
\usepackage{ulem}

\newcommand{\HI}{{\ion{H}{1}}}

\newcommand{\kms}{$\,$km$\,$s$^{-1}$}
\newcommand{\WHz}{$\,$W$\,$Hz$^{-1}$}
\newcommand{\ergs}{$\,$erg$\,$s$^{-1}$}

\newcommand{\mJybeam}{mJy beam$^{-1}$}

\newcommand{\muJybeam}{$\mu$Jy beam$^{-1}$}

\newcommand{\tspin}{$T_{\rm spin}$}

\newcommand{\alwmath}[1]{\ifmmode#1\else$#1$\fi}

\def\HI{\ion{H}{i}}

\def\emph#1{{\sl #1}}
\newcommand{\ltsima} {$\; \buildrel < \over \sim \;$}
\newcommand{\gtsima} {$\; \buildrel > \over \sim \;$}
\newcommand{\lta} {\lower.5ex\hbox{\ltsima}}
\newcommand{\gta} {\lower.5ex\hbox{\gtsima}}

\newcommand{\p}[1]{$^{-#1}$}

\usepackage{txfonts}
\begin{document} 

   \title{
 Jet--ISM interaction regulating the life cycle of the \\ young and restarted radio AGN OQ~208 }

\authorrunning{Murthy et al.}
\titlerunning{\HI\ in OQ208}
\author{Suma Murthy\inst{1,2,3}, Raffaella Morganti\inst{4,5}, 
Tom Oosterloo\inst{4,5}, Zsolt Paragi\inst{3}, \\ Monica Orienti\inst{6}, Robert Schulz\inst{4,7}, Tim Shimwell\inst{4,8}, Henrik W. Edler\inst{4} }
\institute{
Joint ALMA Observatory, Alonso de C\'ordova 3107, Vitacura, Casilla 19001, Santiago de Chile, Chile.\\
\email{suma.murthy@alma.cl}
    \and
European Southern Observatory, Alonso de C\'ordova 3107, Vitacura, Casilla 19001, Santiago de Chile, Chile.
    \and
Joint Institute for VLBI ERIC, Oude Hoogeveensedijk 4, 7991 PD Dwingeloo, The Netherlands. 
    \and
ASTRON, the Netherlands Institute for Radio Astronomy, Oude Hoogeveensedijk 4, 7991 PD, Dwingeloo, The Netherlands. 
    \and
Kapteyn Astronomical Institute, University of Groningen, Postbus 800, 9700 AV Groningen, The Netherlands.
    \and
INAF - Istituto di Radioastronomia, Via P. Gobetti 101, I-40129 Bologna, Italy.
    \and
Leiden University, Snellius, Niels Bohrweg 1, 2333 CA, Leiden, The Netherlands.
\and
Leiden Observatory, Leiden University, PO Box 9513, 2300 RA Leiden, The Netherlands.
}

   \date{Received 19 September, 2026, accepted 3 December, 2026}
 \abstract
{We present global very long baseline interferometry (VLBI)  \HI\ absorption observations of OQ~208, one of the youngest radio sources ($\sim$250 yr) and a compact symmetric object (CSO). Earlier observations of this source with a low spatial resolution made with the Westerbork Synthesis Radio Telescope detected  \HI\ absorption, including a broad blueshifted component likely associated with an outflow.  With our VLBI observations, we confirm the presence of \HI\  on  parsec scales. We detected  \HI\ only against the weaker western radio lobe, which is only $\sim$6 pc in size. The absorption line appears to be broad, with a total width of about 700 \kms\, spanning systemic and blueshifted velocities. Hard X-ray observations have already revealed a Compton-thick torus that causes the free-free absorption at the same location. The high \HI\ column density ($N_{\HI} \simeq 7 \times 10^{22}$ cm$^{-2}$ for \tspin\ = 100 K) strongly suggests that the absorbing \HI\ is part of this same dense structure.
The large velocity width of the absorption detected against a parsec-scale structure, together with the  presence of blueshifted \HI\ gas, suggests that the radio plasma interacts with the ambient medium to create a bubble of gas that expands perpendicular to the jet direction. This is consistent with results from the multi-epoch VLBI monitoring of the radio structure  and with  expectations from numerical simulations.  Furthermore, our observations confirm the presence of a diffuse component, $\sim$44~pc from the CSO, that was previously proposed to be a remnant structure. However, the spectral properties indicate a more complex situation. By including the LOFAR flux density measurements at 150 and 54~MHz, we found a flattening in the spectral index at low frequencies for this structure and estimate its age to be in the range $8 - 14\times 10^3$ yr for  $B_{\rm eq}= 2 - 3$ mG. Thus, this structure might be the result of the plasma flow being only temporarily disrupted by its interaction with the dense medium.  A similar scenario might also be at the origin of other dying young sources reported in the literature.  These sources are indeed predicted to exist by simulations of radio source evolution. The difficult life of OQ~208 adds to the picture that a variety of parameters (including the local environment) strongly affect the evolution of the radio plasma.  }
   \keywords{galaxies: active - radio lines: galaxies - galaxies: individual: OQ~208}
   \maketitle 
\nolinenumbers


\section{Introduction}
\label{sec:Introduction}

Recent studies of the life cycle of radio active galactic nuclei (AGN) show a variety of timescales that can characterise their evolution (see e.g.\ \citealt{Morganti24} for a review). For example, recent simulations suggested that a power-law distribution of source ages can explain the observed fractions of dying or remnant sources and restarted radio sources \citep{Shabala20}. These predictions are  supported by the discovery a population of young dying sources (with ages $< 10^6$ yr; \citealt{Kunert06,Orienti23}) and cases of restarted activity in young remnant objects \citep{Orienti23}. 
The discovery of parsec-scale remnants of previous phases in the radio activity in young restarted radio sources such as J1511+0518 \citep{Orienti08} suggests that the interval between successive active phases can be as short as $10^{3} - 10^{4}$ yr.

The processes that determine the duration of the on--off cycle are not yet fully understood. While a variety of mechanisms have been proposed for the triggering of the activity (see e.g.\ \citealt{Ramos12,Storchi19,Combes23} for reviews), the processes that cause the cessation of the activity remain unclear. 
To explain short-lived young radio sources, \citet{Czerny09}  proposed a scenario involving radiation-pressure instability that can cause  intermittent activity of the central engine and recurrent radio outbursts lasting $10^{3}-10^{4}$ years that regularly repeat every $10^{5}-10^{6}$ years. Alternatively, the accretion of discrete clouds of gas providing the fuel can result in discrete phases of activity (e.g.\ \citealt{Tremblay16,Gaspari17,Maccagni18}). Temporary disruption of the jet flow  has also been observed in a few cases (e.g.\ \citealt{Kukreti22}), suggesting a prominent role of the gas-rich environment in these processes \citep{Nyland20}.  Finally, an interplay between the gas feeding and the AGN feedback resulting in an on-off cycle was also observed (e.g.\ in 3C~84 \citealt{Oosterloo24}).

Thus, the rapidly alternating on and off phases help us to understand the processes that trigger the nuclear activity as well as the effect of the activity on the surrounding medium.
The early phases  ($<10^6$ yr, \citealt{ODea21}) of radio jets affect the interstellar medium (ISM) more directly. For example, they can produce jet-driven gas outflows seen in warm ionised gas (see e.g.\ \citealt{Holt08,Shih13,Kukreti23,Harrison18,Miranda25} and references therein), and in cold atomic (\HI) and molecular gas (e.g. \citealt{Morganti05,Morganti23,Harrison24,Murthy25,Audibert25} and references therein). Simulations of jets expanding in a clumpy gaseous medium have also highlighted the importance of the early stages of young radio jets (e.g.\ \citealt{Mukherjee18,Tanner22,Dutta24}). A shorter activity cycle allows the jet to restart more frequently, thereby increasing the frequency with which the radio plasma interacts with the ISM and affects its kinematics and physical conditions.  

We study the properties of the \HI\ gas and radio continuum of  OQ~208. This is one of the youngest radio galaxies known \citep[$\sim$250 yr;][]{Wu13} and is embedded in a rich gaseous medium. It offers an opportunity to study the earliest phases of the expansion of the jet in the surrounding gas. 
This AGN has been studied extensively in several wavebands (see below) and has many interesting properties. One of them is the broad \HI\ absorption found using the Westerbork Synthesis Radio Telescope (WSRT) at low spatial resolution \citep{Morganti05}, with the line width possibly indicating the presence of cold gas outflows. These results motivated the VLBI observations we present here to localise the \HI\ and, possibly, study the interplay between the radio plasma and the ISM.  

The paper is organised as follows. In Sect.\  \ref{sec:Properties} we describe the properties of OQ~208 and the motivation for the new observations. In Sect. \ref{sec:Observations} we describe the VLBI observations and the data reduction (Sect.\ \ref{sec:VLBIobs}), as well as the inspection of the images from the LOw-Frequency ARray (LOFAR) Two-metre Sky Survey (LoTSS; \citealt{Shimwell26}) at 150 MHz and the LOFAR LBA Sky Survey (LoLSS; \citealt{Gasperin23}) at 54~MHz (Sect.\ \ref{sec:Lofar}) to complement the analysis of the radio continuum. In Sect.\ \ref{sec:Results} we present the results obtained for the \HI\ and the radio continuum, and we discuss the implications in Sect.\ \ref{sec:Discussion}. 

\begin{figure}
  \centering
\includegraphics[width=8.0cm]{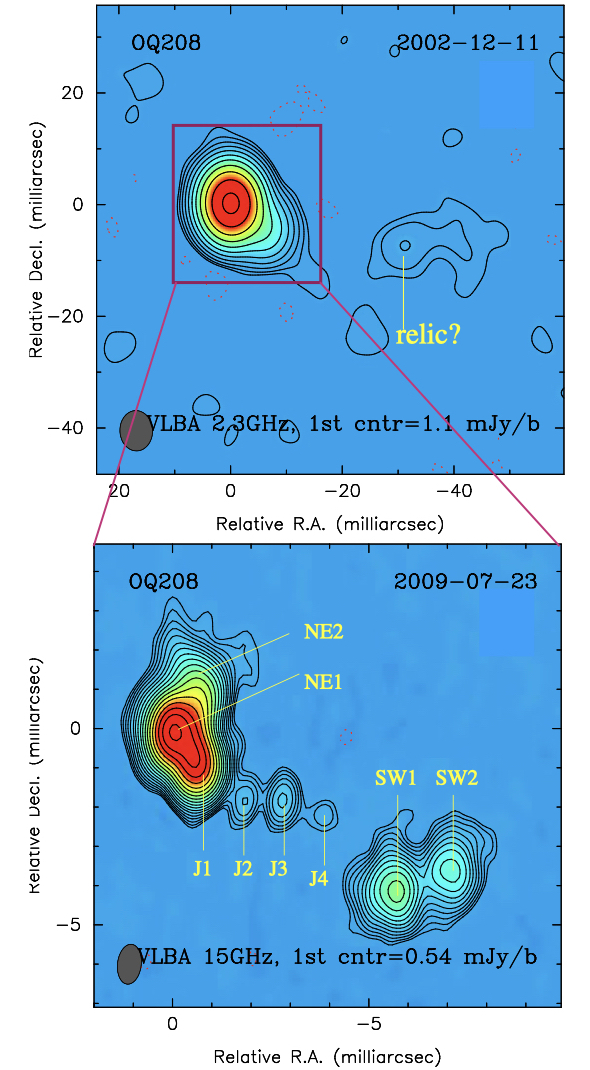}
 \caption{Total intensity images of OQ~208 reproduced from \cite{Wu13}. \textit{Top}: Tapered 2.3-GHz VLBI image, displaying, in addition to the central component, the extended remnant emission at $\sim$30 mas west of the primary structure. \textit{Bottom}: Detailed structure of the central source. Each mini-lobe is resolved into two hotspots. }
\label{fig:MultiStructure}
\end{figure}

\begin{table*}
\caption{Observations and imaging parameters.}
\centering
\begin{tabular}{cccccccccccc}
\hline\hline
Project & $\nu_{\rm{obs}}$ & on-source & BW  & $\Delta v$ & beam-size & PA & RMS$_{\rm{cont}}$ & RMS$_{\rm{cube}}$ \\  & (MHz) & (hours) & (MHz) &(km s$^{-1}$) & mas $\times$ mas & ($^\circ$) & (mJy beam\p{1}) & (mJy beam\p{1}) & Notes \\ (1) & (2) & (3) & (4) & (5) & (6) & (7) & (8) & (9) & \\ \hline

GM062A  & 1322.27 & 15.25 &  16 & 7  & \phantom{1}7.3 $\times$ 4.5 & --33 & 0.45 & 0.4 & Natural\\
GS045A & 1319.25 & 13.48  &  16   & 7  & 15.8 $\times$ 3.2 & --14 & 0.13 & 0.5 & Robust --1\\
GS045A & 1319.25 & 13.48  &  16   & 7  & 21.3 $\times$ 3.3 & --11 & 0.2\phantom{0} & 0.5 & Natural \\
 \hline
\end{tabular}
\tablefoot{The columns list the (1) project code, (2) central frequency of the band, (3)  on-source time, (4) bandwidth, (5) velocity resolution, (6) beam size, (7) beam position angle, (8)  RMS noise in the continuum map, and (9)  RMS noise in the spectral cube at the velocity resolution mentioned in (5).
\\ Participating stations: 
GM062A: Effelsberg (Germany); Westerbork phased array (the Netherlands); Onsala (Sweden); the VLBA stations: Hancock, North Liberty, Fort Davis, Los Alamos, Kitt Peak, Pie Town, Owens Valley, Brewster, Mauna Kea, Green Bank Telescope, Arecibo telescope (USA).
GS045A: Effelsberg (Germany); Westerbork (the Netherlands); Jodrell-Bank (the United Kingdom); Onsala (Sweden); Torun (Poland); the eMERLIN stations Cambridge, Darnhall, and Pickmere (the United Kingdom); and the VLBA stations Hancock, North Liberty, Fort Davis, Los Alamos, Kitt Peak, Pie Town, Owens Valley, Brewster, and Mauna Kea (USA).}
\label{tab:obs_info}
\end{table*}

\section{Properties of OQ~208}
\label{sec:Properties}

The radio galaxy OQ~208 is hosted by the gas-rich galaxy Mrk~668 (RA: 14$^{\rm h}$07$^{\rm m}$00\fs3944, Dec.: +28$^\circ$27$^\prime$14\farcs690),  located at a redshift of  $z=0.07662$\footnote{
We adopt a flat Universe with the following parameters: $H_0 = 70$ \kms\ Mpc$^{-1}$, $\Omega_\Lambda = 0.7,$ and $\Omega_{\rm M} = 0.3$. For the redshift of  $z = 0.07662$ (systemic velocity $V_{\rm sys} = 22 985$ \kms; \citealt{Marziani93}), this gives a luminosity distance of 349.4 Mpc and an angular-diameter distance of 301.4 Mpc so that 1 arcsec = 1.461 kpc.} \citep{Marziani93}. This redshift estimate was  confirmed by the CO(1-0) detection with the IRAM 30-meter telescope by \cite{Ocana10}.  

The radio source is classified as a compact symmetric object (CSO) and has an intermediate radio power of $P_{\rm 1.4~GHz} = 10^{25.0}$~\WHz\ \citep{Wu13}. VLBI images of OQ~208 (see Fig.\ \ref{fig:MultiStructure}; reproduced from \citealt{Wu13}) revealed the characteristic CSO morphology of two compact (mini-)lobes separated by $\sim$7 mas (i.e.\ 10 pc) along the NE--SW direction \citep{Stanghellini97,Wu13}. The location of the core is still uncertain. \citet{Stanghellini25} reported a weak compact component between the two lobes. However, with the data  available, they were not able to derive a value for the spectral index to conclusively confirm this as the core. \citet{Punsly26} suggested an alternative interpretation in which the nucleus is within the component NE1 (as marked in Fig. \ref{fig:MultiStructure}). Their interpretation was partly based on the reported outward motions of jet components away from NE1. However, their spectral index estimate was based on measurements at only two high frequencies and is consistent with a steep spectrum for NE1. It therefore does not by itself provide compelling evidence that NE1 hosts the nucleus. Combined with the other properties of the source described below, this leads us to consider the double-lobed CSO structure as the most likely scenario for OQ~208.

The integrated spectrum of OQ~208 exhibits a peak with a turnover frequency of $\sim$4 GHz \citep{Stanghellini97}. This was attributed to synchrotron self-absorption (SSA) or free-free absorption (FFA) or to a combination of these two processes. This is considered a signature of a young radio source. In addition to the CSO, OQ~208 exhibits a third diffuse component located 30 mas ($\sim$44 pc) west of the CSO \citep[][see the top panel of Fig.\ \ref{fig:MultiStructure}]{Luo07,Wu13}. This component has been suggested to be a remnant of a previous episode of activity. Throughout this paper, we refer to this feature as the ``diffuse component'' and discuss its nature in Sect.\ \ref{sec:Discussion}.

\begin{figure}
  \centering
\includegraphics[width=8.5cm]{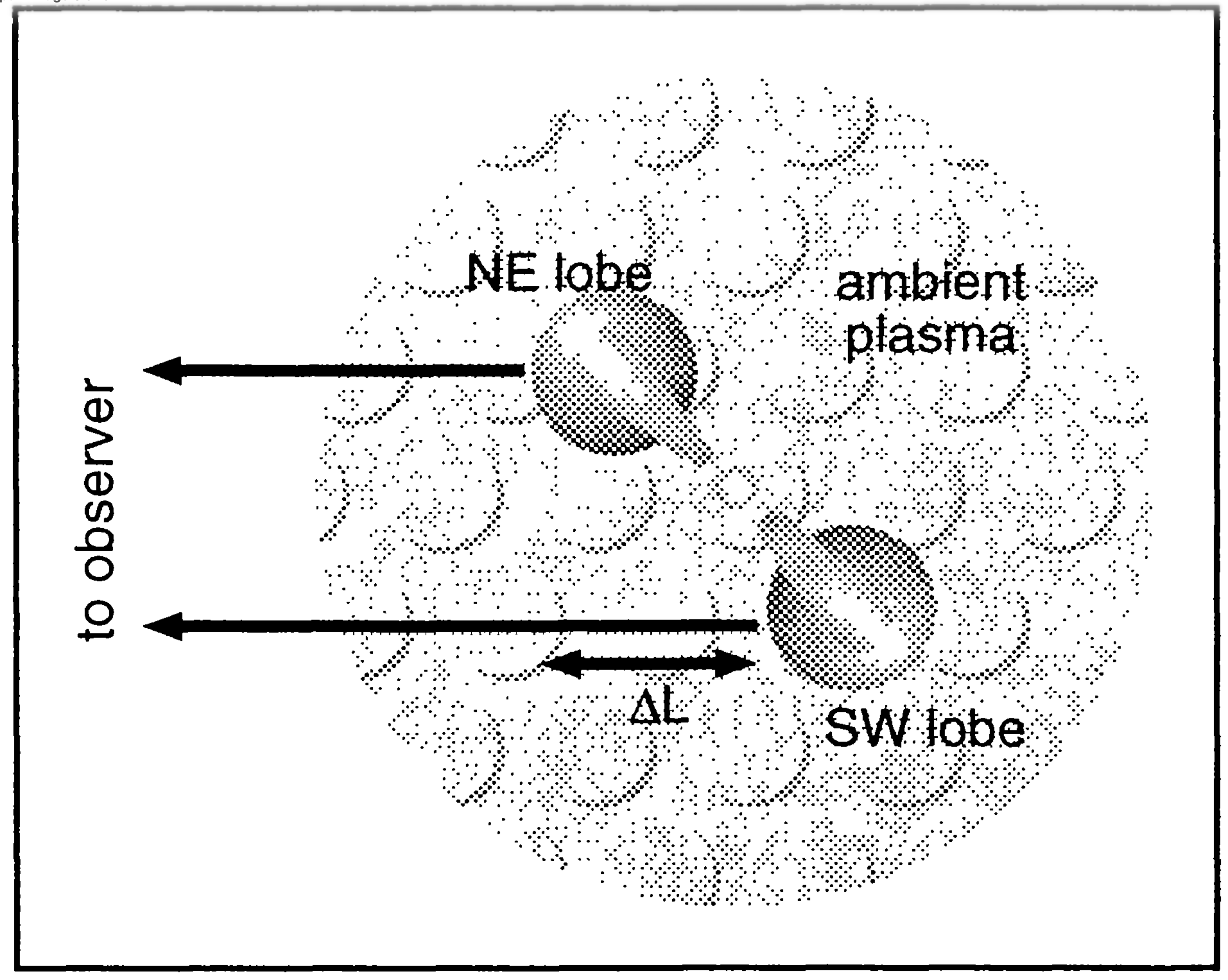}
 \caption{Sketch taken from \cite{Kameno00} of the geometry and distribution of gas around OQ~208 to explain the observed FFA. This cartoon can also explain the results of our \HI\ absorption observations.}
\label{fig:Kameno}
\end{figure}

The mini-lobes of the CSO are asymmetric in flux density, particularly at low frequencies. Based on  multi-frequency high-resolution observations, \cite{Kameno00} and \cite{Xie05} concluded that OQ~208 is embedded in a dense medium and that FFA is the most likely explanation for these observed properties. They proposed that the western lobe is observed through a longer column of the absorbing gas, explaining the asymmetry \citep[see the cartoon in Fig. \ref{fig:Kameno}, taken from][]{Kameno00}. They derived the electron temperature ($T_{\rm e}$) and density of the gas ($n_{\rm e}$) that cause the free-free absorption to be in the range $10^4$ $<T_{\rm e}<6\times 10^7$ K and $6\times 10^2$ $<n_{\rm e}<7\times 10^5$ cm$^{-3}$, respectively. Based on the asymmetry, they further estimated an absorbing path length of $0.5-30$ pc. In Sect. \ref{sec:Discussion} we connect this with our \HI\ absorption results.

The multi-epoch radio VLBI observations presented by \cite{Wu13} show that the radio lobes expand at a rate of $\sim 0.027$ mas yr$^{-1}$. 
Using these measurements, the authors derived a projected speed of $ 0.133 c$, indicating only mildly relativistic motion, and an angle of $\sim$$80^\circ$ with respect to the line of sight, implying that the source lies close to the plane of the sky. The kinematic age of OQ~208 is $255 \pm 17$ yr, making it one of the youngest CSOs known. Interestingly, the lobes  not only exhibit radial expansion, but also significant lateral motion (\citealt{Wu13}, their Fig.~4). This is relevant for interpreting the properties of the gas outlined below, particularly those of the \HI. 

Based on the optical spectra, the host galaxy is classified as a type 1 Seyfert object with broad Balmer lines that are highly variable in flux and profile shape \citep{Marziani93}. The authors interpreted these variations, and correlations among them, as evidence of a system of radiatively accelerated outflowing clouds.  The variability in the broad optical lines complicates the determination of the source redshift. Consequently, \cite{Marziani93} derived the redshift using only the narrow component of the emission lines. The type 1 optical classification is somewhat surprising given that the radio source appears to lie close to the plane of the sky.

The host galaxy, Mrk~668, is rich in gas and dust. Optical imaging reveals a possible tidal feature extending to the south, suggesting an ongoing interaction or merger. This was seen in an image from the Nordic Optical Telescope (NOT) presented in \cite{Stanghellini25}. This is even more evident in the image from the DESI Legacy Survey shown in \cite{Meusinger24} and also in Fig. \ref{fig:OpticalImage}. This image further shows  shell structures, reinforcing the scenario of a merger that occurred in the recent past. The galaxy also exhibits stronger mid-infrared H$_2$ emission than expected from its observed star formation rate and is therefore classified as a molecular hydrogen emission galaxy (MOHEG; \citealt{Guillard12,Lanz16}). This excess emission is likely the result of a jet--ISM interaction \citep{Lanz16}. Cold molecular gas traced by CO(1--0) was also detected in this source at low spatial resolution through single-dish observations \citep{Ocana10}. The integrated CO profile exhibits the clear double-horned shape that is characteristic of a rotating structure, with a velocity width of about 400~\kms.

\begin{figure}
  \centering
\includegraphics[width=8.5cm]{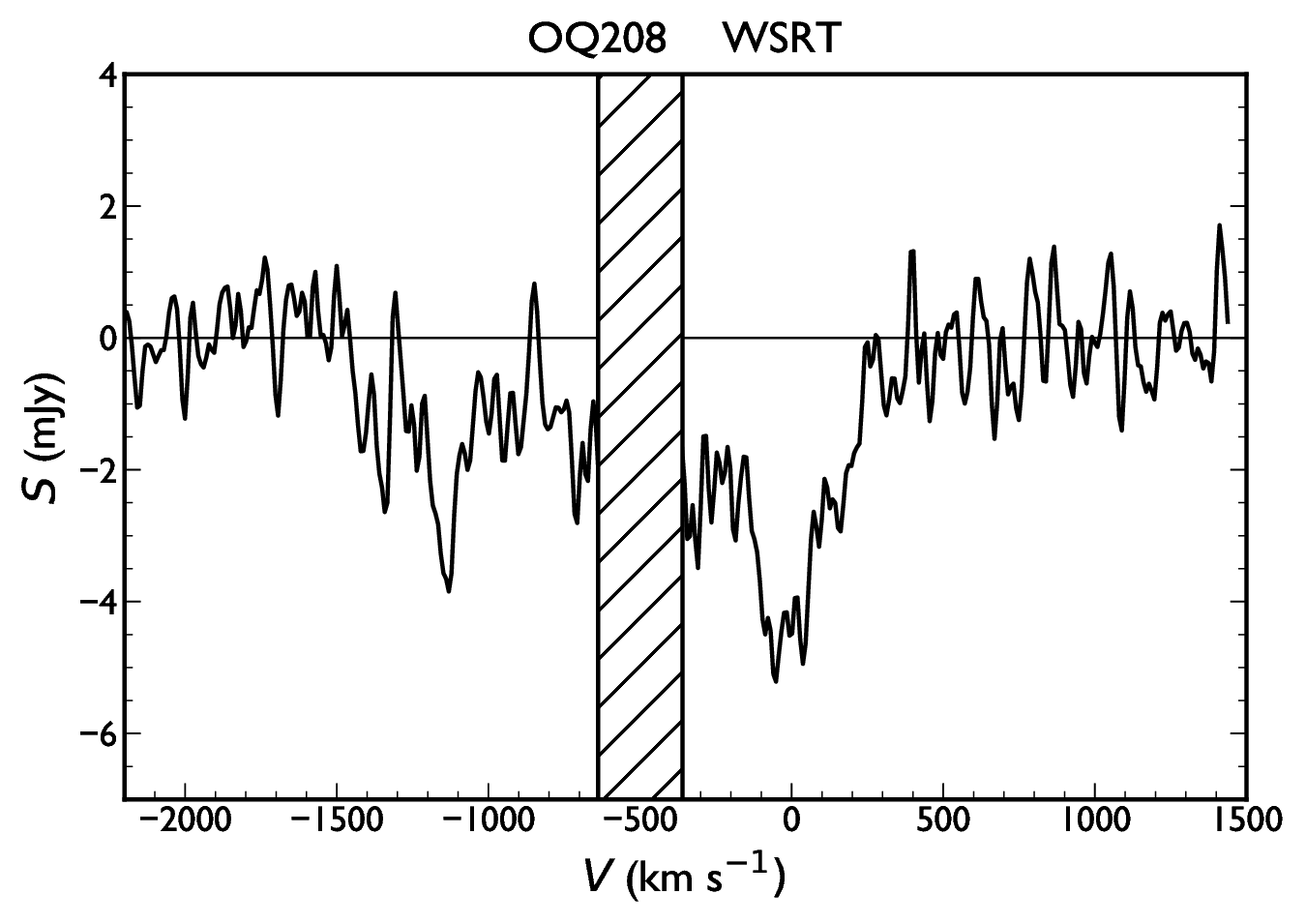}
 \caption{\HI\ absorption profile taken from \cite{Morganti05} towards OQ~208 at low resolution with the WSRT  (see text for details). Some RFI were present in the WSRT spectrum at the frequencies marked with the dashed area. 
}
\label{fig:WSRTprof}
\end{figure}

\HI\ has been detected in absorption with one component centred close to the systemic velocity \citep{Vermeulen03,Morganti05,Orienti06,Gupta06},  and a much broader blueshifted component extending in velocity to about --1000 \kms\ \citep{Morganti05,Orienti06}. This is  shown\footnote{The original  data of the two WSRT observations are no longer available. We can therefore only reproduce the figure in the respective papers.} in Fig. \ref{fig:WSRTprof}, and it is clearly broader than the velocity range of the rotating cold gas observed in CO(1-0) emission. A fast neutral atomic gas outflow is proposed to give rise to the broad \HI\ component. Identification of the location of \HI\ is one of the main goals of the present paper and provides the motivation for our VLBI observations.  

Finally, a gas-rich medium was also confirmed by X-ray observations with XMM-{\it Newton} and $NuSTAR$. These data revealed Compton-thick high-column-density gas ($N_{\rm H} = 10^{23} - 10^{24}$ cm$^{-2}$), consistent with a dusty torus \citep{Guainazzi04,Sobolewska19}. Furthermore, \cite{Sobolewska19} suggested that this can be reconciled with the optical classification of the source as a type 1 AGN if the torus is porous.

In summary, OQ~208 provides an excellent opportunity to investigate the effect of the radio plasma on the surrounding medium during the earliest stages of its evolution and to place these results in the broader context of the effect of the radio AGN jets on their host galaxies.

\section{Observations and data reduction}
\label{sec:Observations}

\subsection{Global VLBI  observations} 
\label{sec:VLBIobs}

Phase-referenced global VLBI \HI\ observations were carried out in March 2006 (project code: GM062A) and again in May 2019 (project code: GS045A). The observing runs included the European VLBI Network (EVN) and the Very Long Baseline Array (VLBA). 

For the 2006 observations, a total of 15 stations from the EVN and VLBA participated, including the Green Bank  (GBT) and the Arecibo telescopes. The EVN stations observed for 12 hours, while the VLBA stations observed for 12.5 hours, with an overlap of 6.5 hours between the two arrays. The total on-source time was 15.25 hours. We used 4C\,39.25, 3C\,279, 3C\,273, and J1310+3220 as fringe finders and bandpass calibrators and J1329+3154 as the phase-reference calibrator. The two polarisations (RR and LL) were correlated as different passes with a bandwidth of 16 MHz centred on 1322.27 MHz and subdivided into 512 channels. The two passes containing these polarisation products were combined during the data reduction. 

The 2019 observations were carried out with a total of 17 stations, including the eMERLIN stations from the two arrays. The EVN stations observed for 10.5 hours, while the VLBA stations also observed for 10.5 h with a three-hour overlap between the arrays and a total on-source time of 13.48 hours. We used 3C\,345 as a fringe finder and bandpass calibrator and J1419+2706 as the phase-reference calibrator. The experiment was correlated into two separate passes: a continuum pass with a bandwidth of 64 MHz, divided into four sub-bands with 128 channels in total, containing all four polarisation products (RR, LL, RL, and LR)  and a spectral line pass of 16 MHz with 512 channels containing only RR and LL polarisation products. The continuum pass was centred at 1327.25 MHz, while the spectral line pass was centred at 1319.25 MHz.

As the two observations were conducted nearly 13 years apart, we reduced the two datasets separately. For both datasets, we followed the standard VLBI data reduction procedures using the astronomical image processing system (AIPS) described in detail in \citet{Schulz18,Schulz21} and \citet{Murthy24}. This involves correcting for a priori gain, parallactic angle, ionospheric dispersive delay, and instrumental delay corrections wherever relevant, followed by a global fringe fit, bandpass calibration, self-calibration of the target $uv$ data, continuum subtraction, de-redshifting, and the final imaging of each channel, after combining the RR and LL polarisation products to Stokes I, to obtain the final spectral cube.  We used $z=0.07662$ \citep{Marziani93,Ocana10} for de-redshifting the $uv$ data. The continuum was subtracted in the cube using a second-order fit to the line-free channels. Because the absorption covers a wide range of velocities, relatively few channels are available for this, implying some overall uncertainty in the continuum subtraction. We estimate this uncertainty to be systematic at a level of about 0.5 mJy. The continuum images and the spectra we present are from the 2019 cube. The quality of the 2006 line data is much lower than that of the 2019 observations. Therefore, we decided to use the 2006 spectrum only as a qualitative consistency check and did not use it for any quantitative estimations (more details in Sect. \ref{sec:Results}). We made the final continuum images and spectral cubes using natural and robust = --1 weighting using the same convolving beam for the continuum and line data. The continuum image and the spectra from the two observing epochs are presented in Fig. \ref{fig:VLBIcont}. The continuum image and the spectrum in black are from our 2019 data, and the grey spectrum is from the 2006 data.  For the final results, we degraded the velocity resolution to 21.5 \kms. The observational details, as well as the image and cube properties, are listed in Table \ref{tab:obs_info}. 

Our derived continuum fluxes of the 2019 observations are significantly lower than those found for the 2006 data. The total continuum flux density at 1320~MHz measured from the 2006 observations is $851 \pm 85$ mJy, consistent within errors with the observations presented in \cite{Orienti06}, who reported 826 mJy (see their Table 1). However, for the 2019 data, we obtained a total flux density of only $660 \pm 66$ mJy. In addition, in the 2019 data, the flux of the extended remnant source, which is not expected to vary on such short timescales, is also lower than that derived in previous observations at similar frequencies. This indicates that source variability cannot be the cause of the flux discrepancy.

\cite{Stanghellini97} reported that no variability was found in the source at 1.7~GHz. \citet{Wrobel22} presented  43 years of VLA monitoring of the source and reported that after a rise in the period $1990-2000$, the flux density of  OQ~208 at 1.465~GHz stayed quite stably at the level of $\sim$$950 \pm 50$ mJy. Furthermore, the EVN observations at 1.6 GHz of OQ~208 as a fringe finder in another project (RSG13) observed within a few months of our observations also show higher flux densities that are consistent within the errors with \citet{Wrobel22}. The total flux density from the EVN project EM178 observed with OQ~208 as a fringe finder in 2024 also agrees with this measurement. 

Thus, we conclude that the flux density measurements in our 2019 observations have technical issues. A very careful inspection of the data, however, did not reveal anything to help resolve this. Therefore, we scaled up the flux density measurements from our 2019 observations using a factor estimated as follows. 

First, we extrapolated our measurement at 1320~MHz ($660 \pm 66$ mJy, from our 2019 observations) to that of \citet{Wrobel22} at 1465 MHz using an inverted spectral index\footnote{In this paper, the spectral index $\alpha$ is defined as  $S \propto\nu^{\alpha}$} of 1.5 following \citet{Stanghellini97}. Extrapolation to 1465 MHz yielded ($772 \pm 77$) mJy. Then, we estimated the scaling factor defined as the ratio of the flux density reported by \citet{Wrobel22} of ($950 \pm 50$) mJy to the extrapolated measurement from our data. We obtained a scaling factor of 1.23. We then scaled the integrated flux density of the CSO as well as the diffuse component up (obtaining a total flux of ($819 \pm 82$) mJy, as listed in Table \ref{tab:Fluxes}). In the discussion below, wherever needed, we make use of these rescaled values. This means that the spectral indices, particularly for the diffuse component, need to be taken with caution. However, the general conclusions described below hold despite the uncertainty introduced by this scaling. In any case, when we extrapolate the flux density measurement of ($851 \pm 85$) mJy from our 2006 observations at 1320 MHz to that of 1465 MHz in the same way as above, the measurement agrees with \cite{Wrobel22}, indicating that no flux is missing in these VLBI observations.

\subsection{Continuum images from LOFAR }
\label{sec:Lofar}

\begin{figure*}
  \centering
\includegraphics[width=17cm]{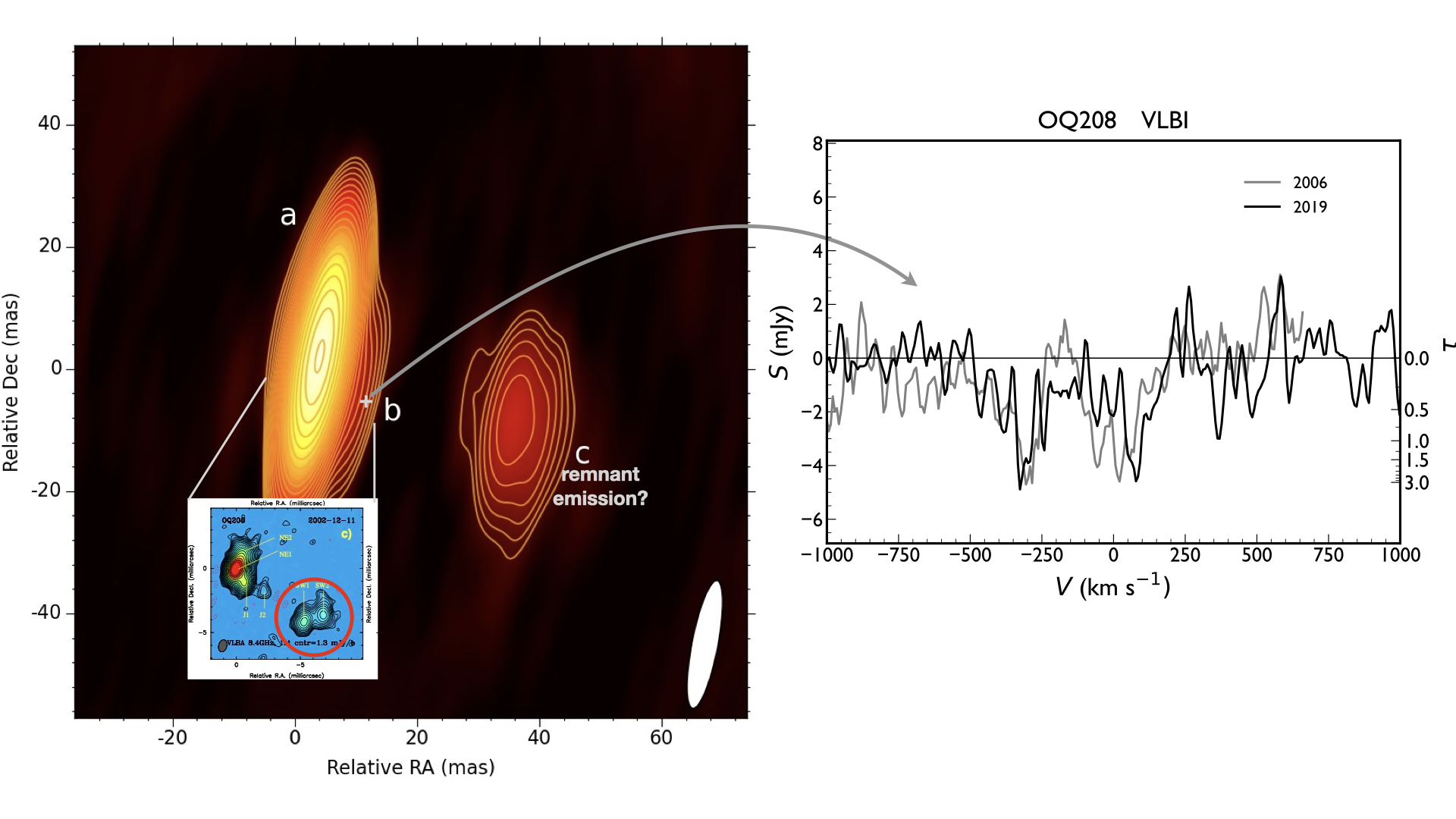}
 \caption{\textit{Left}: Continuum emission obtained from the global VLBI data (using robust = --1 weighting). The contour levels start at 5$\sigma$ and increase in steps of $\sqrt{2}$. Components \textit{a} and \textit{b} are the two lobes constituting the CSO, and component \textit{c} is the diffuse component. The white cross on component b indicates the location of the \HI\ absorption. The inset shows the higher-resolution image from \cite{Wu13}. The W lobe against which the absorption is detected is indicated as a red circle. The morphology of this lobe is clearly visible at this higher resolution. \textit{Right}: \HI\ absorption profile at the location of the W lobe. The dark line show the spectrum extracted from our 2019 data, and the grey line show the profile from our 2006 data. The spectra have a velocity resolution of 21.5 \kms. On the y-axis to the left, we show the flux density, and to the right, we show the optical depth. The spectrum has been de-redshifted using a redshift of $z = 0.07662$ (systemic velocity $V_{\rm sys} = 22985$ \kms) from \citet{Marziani93}.}
\label{fig:HIprofiles}
\label{fig:VLBIcont}
\end{figure*}

Because of the diffuse component west of the main source (marked c in Fig. \ref{fig:VLBIcont}) that was proposed to be a remnant structure (see \citealt{Luo07,Wu13}), it is worth exploring the properties of OQ~208  at low frequencies. To do this, we used LOFAR images at 150 and 54~MHz. For the former, we inspected the two LoTSS pointings (P210+30 and P213+30) where OQ~208 was located at 1\fdg9  from the field centre. These observations were carried out with the standard LoTSS survey setup \citep[see][for details]{Shimwell22}.

The resolution of the 150 MHz images is 6 arcseconds and the RMS noise is $\sim$160 \muJybeam.
Interestingly, the image extracted from the LoTSS DR2 shows a possible extension to the north, while this structure is absent in the image from the recent DR3 release \citep{Shimwell26}. In order to further confirm the structure and improve the image quality, the $uv$ data of the target were extracted from the self-calibrated DR2 data after subtracting all  sources located in the field of view other than OQ~208 (following the procedure presented in \citealt{Weeren21} and used in \citealt{Kukreti22} for 3C~293).  Additional self-calibration and imaging loops were then performed on the extracted dataset. The northern extension is not seen in the new re-calibrated image, confirming the source to be unresolved on the 6$^{\prime\prime}$ scale of LOFAR at 150~MHz. The Gaussian fit of the source gives 7\farcs06 $\pm$ 0\farcs17 $\times$ 6\farcs78 $\pm$ 0\farcs16 , and the integrated flux is $106.9\pm 10.7$ mJy, with the error being dominated by the flux scale uncertainty of 10\%. Following Fig.\ 7 of \cite{Shimwell22}, this means that   OQ208 is unresolved in the LOFAR data.

The source OQ~208 was also observed with  LOFAR  at 54~MHz in the LoLSS pointings P210+27, P210+30, and P213+27 \citep{Gasperin23}. Following the same procedure as for the LoTSS data, the source was extracted from the $uv$ data and additional self-calibration was performed.
At the resolution of these observations ($24^{\prime\prime} \times 13^{\prime\prime}$, $-79^\circ$), the source is unresolved, and we derived an integrated flux of $60 \pm 8$ mJy.
The implications of the  properties of OQ 208 at these low frequencies are discussed in Sect.\ \ref{sec:LOFAR}. 

\section{Results}
\label{sec:Results}

\subsection{Parsec-scale continuum }

The continuum image obtained from our VLBI observations is shown in Fig. \ref{fig:VLBIcont} and the fluxes of the various components are summarised in Table \ref{tab:Fluxes} (in the 2019 observations, the scaling factor was applied as discussed in Sect. \ref{sec:VLBIobs}). At the frequency and spatial resolution of our observations (see Table \ref{tab:obs_info}), two main structures are detected over a spatial scale of about 40 mas, corresponding to 58 pc. 

The brightest component in the east is the CSO (see Sect. \ref{sec:Properties}), consisting of two lobes with a dominant component, marked {\sl a} in Fig. \ref{fig:VLBIcont}, and a weak extension to the west, marked {\sl b}. The continuum structure of the CSO appears to be extremely asymmetric, with the western lobe much fainter than the eastern lobe (by a factor of  $\sim$160). Although the difference in angular resolution of the two studies does not allow us an exact comparison, this is consistent to first order with the results presented in \cite{Kameno00}.  Thus, the confirmed trend of larger asymmetry at relatively low (1.4~GHz) frequency is consistent with the free-free absorption at the location of the western lobe, as suggested by \cite{Kameno00} (see also below). 

The westernmost component (component {\sl c}) is diffuse and located about 30 mas ($\sim $44~pc) from the CSO, in agreement with previous observations (\citealt{Wu13} and \citealt{Luo07}). In our VLBI image, this component is resolved (about 20 mas or 30~pc in size) roughly in the E-W direction. Its total flux density is 16.6 mJy and the peak flux density is 7.5 \mJybeam in the 2019 image after the flux rescaling. The integrated flux is $25 \pm 2.5$ mJy in the 2006 observations, which is more similar to that found by \cite{Luo07}. 

\subsection{Parsec-scale absorbing gas}

The source OQ~208 was unresolved at the WSRT resolution of $\sim$15" \citealt{Morganti05,Orienti06}. The spatial resolution of ur VLBI observations is far higher ($\sim$16 mas), and we therefore only detect absorption against the  weak {\sl b} component of the CSO. No \HI\ absorption against the much stronger {\sl a} component. 

The WSRT \HI\ absorption spectrum is shown in Fig. \ref{fig:WSRTprof}. The absorption feature is very broad, with a full width at zero intensity (FWZI) of $\sim$1800 \kms. The VLBI \HI\ profile  is dominated by two absorption features. One feature is centred at 80 \kms\ with respect to the systemic velocity and has an FWZI of $\sim$300 \kms. The second feature is blueshifted by $\sim$330 \kms\ with respect to the systemic velocity and has an FWZI of $\sim$350 \kms. The combined width of these absorption features is less than that detected with the WSRT. Nonetheless, it covers a large fraction of the velocity range seen in the WSRT profile. This partial recovery could be due to the limitations of the data or to the extension of the absorbing gas, which is detected against the diffuse continuum at the WSRT scales. 

The two features in the VLBI spectrum both show a peak absorption of $\sim$4.8 mJy ($\sim$10$\sigma$ significance at the raw velocity resolution). This is only slightly lower than the continuum flux of lobe \textit{b} (4.9 mJy) against which the absorption is detected, giving us a peak optical depth\footnote{The optical depth is estimated as $\tau = -\ln(1-\Delta S/c_{\rm f} S_{\rm c})$, where $\Delta S$ is the depth of the absorption line, $S_{\rm c}$ is the continuum flux density, and $c_{\rm f}$ is the covering factor, which is assumed to be equal 1.} $\tau > 1$ ($\sim$3.9 is the nominal value; because the absorption depth approaches the adopted continuum flux density, however, the estimation is highly sensitive to the continuum estimate and is therefore poorly constrained.) The non-detection of any absorption against the much brighter lobe \textit{a} (peak brightness of $\sim$622 mJy) gives us a 3 $\sigma$ upper limit on the \HI\ optical depth on this component of $\tau < 0.002$. Therefore, if gas of comparable properties as in front of lobe \textit{b} were to be covering lobe \textit{a} as well, we would have detected it.

We estimated the combined integrated optical depth for the two absorption features and obtained $\int \tau dv = 413 \pm 100$ \kms\, where the error is dominated by the uncertainty in fitting the continuum. Using the standard formula for estimating the \HI\ column density, 
\[
N_{\HI} = 1.82 \times 10^{18} \ T_{\rm spin}/c_{\rm f} \int \tau\,dv \ \ \ \  {\rm cm}^{-2}, 
\]
where \tspin\ is the \HI\ spin temperature and $c_{\rm f}$ the covering factor, we obtained an integrated column density of ($7.5 \pm 2) \times 10^{20}$ \tspin/$c_{\rm f}$ cm$^{-2}$.  For the conservative assumption of  \tspin = 100 K and a covering factor $c_{\rm f} = 1$, this results in $N_{\HI} \simeq (7.5 \pm 2) \times 10^{22}$ cm$^{-2}$.  Because of the relatively poor data quality, this estimate is quite uncertain, but the \HI\ column density appears to be  much higher than the densities commonly  measured in other radio sources (for the same \tspin), which typically are in the range $10^{20}- 10^{21}$ cm$^{-2}$ (see e.g.\ \citealt{Morganti18}). 

We note again that these estimates were made using the line data from our 2019 observations. The 2006 data  also show the two absorption features at the same location and at comparable velocities, as shown in Fig. \ref{fig:HIprofiles}. However, the quality of the bandpass stability there is lower than for the 2019 data, resulting in a poorer quality continuum image and the \HI\ absorption spectrum. Therefore, the 2006 line data only serve as a qualitative consistency check, and we refrained from obtaining quantitative estimates from the spectrum.

With the estimates of \HI\ optical depths and column densities as well as the information on spatial distribution of the absorption features, we then inferred the morphology and kinematics of the absorbing gas structure. Firstly, the finding that the gas is detected only against the weak component \textit{b} and not against the bright lobe \textit{a} implies that the gas is concentrated away from the core and towards the western mini-lobe of the CSO, as shown in the inset of Fig. \ref{fig:HIprofiles}. We note that this conclusion holds even if the location of the core were to be NE1, as proposed by \cite{Punsly26}. 

Next, the optical depth of the gas is notably high. Although the cases of high optical depth (albeit not so extreme) are known in other young radio sources (e.g.\ \citealt{Orienti06,Morganti11, Chowdhury20}), they are rare. Interestingly, the  number of such known objects has recently been  increased by the results of the untargeted ASKAP First Large Absorption Survey in \HI\ (FLASH) survey  \citep{Yoon25}, which has detected  at least three cases of \HI\ absorption with $\tau>1$ so far. In any case, that the gas is concentrated around the western lobe and its column density is high suggests a connection between the \HI\ and the dense material that causes the free-free absorption observed against the W lobe \citet{Kameno00}.

Finally, the broad and blueshifted \HI\ profile against the small region of the western lobe (only 5.8 pc) suggests that the gas is not merely in regular rotation, but is strongly disturbed. This supports the interaction of the jet with the medium, as predicted by the observed lateral expansion of the W lobe \citep{Wu13}. We discuss this in Sect. \ref{sec:Discussion}.

\begin{figure}
  \centering
\includegraphics[width=8.59cm]{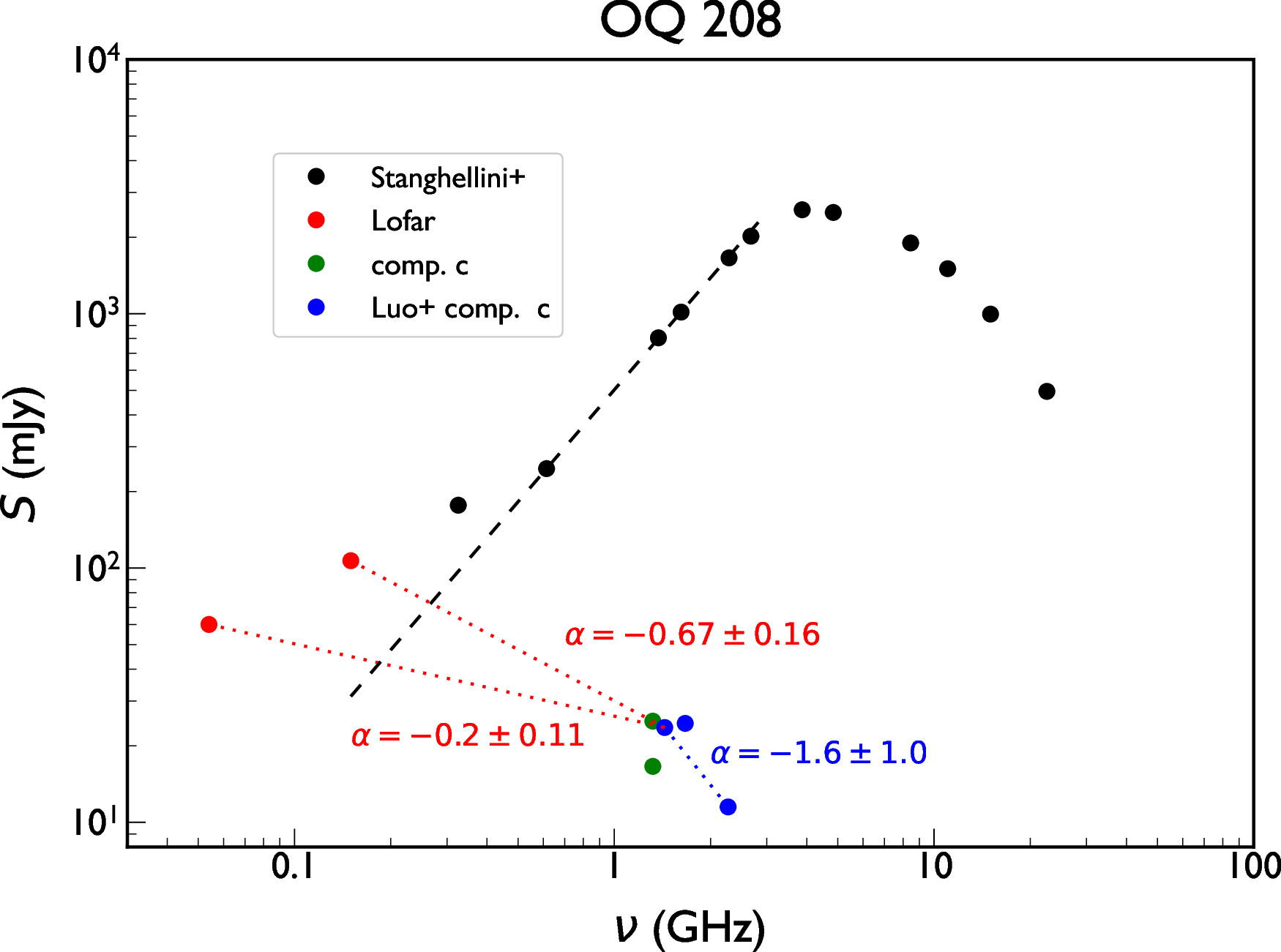}
 \caption{ Spectral index from integrated fluxes presented in \cite{Stanghellini97}. The LOFAR fluxes (red dots) from the observations described in this paper are added. The  typical peaked spectrum from the CSO  has its maximum at $\sim$4 GHz, while the flattening of the slope  observed at low frequencies is even more prominent by the addition of the LoTSS and LoLSS data points. Our fluxes of component {\sl c} as well as those from \citet{Luo07} are also given.}
\label{fig:SpectrumLOFAR}
\end{figure}

\begin{table}
\caption{Continuum fluxes from our observations and from the literature.  }
\tiny
\centering
\begin{tabular}{ccccccc}
\hline\hline
Freq & Total & $a$ & $b$ & $c$  & year & ref \\ 
(1) & (2) & (3) & (4) & (5) & (6) & \\ \hline
54 & $60\pm8$ & &  &   &  & (1,2) \\
150 & $107\pm11$ & &  &   &  & (1,3) \\
1320\rlap{$^*$} & $819\pm 82$ & $798\pm 80$   & $4.9\pm 0.5$ &  $16.6\pm 1.7$ & 2019 & (1) \\
1320 & $851\pm 85$ &  \multicolumn{2}{c}{$826\pm82$}   & \phantom{1.}$25\pm 2.5$  & 2006 & (1) \\
\hline
1320 & 826 & &  &   &  2005 & (4)\\
1438 &  & 777.2 & 9.1 & 23.6  & 2005 & (5) \\
1667 &  & 1010.3 & 11.4 & 24.5  & 2005 & (5) \\
2270 &  & 1347.1 & 66   & 11.5   & 2005 & (5)\\
 \hline
\end{tabular}
\tablefoot{The various components are labelled as in Fig. \ref{fig:VLBIcont}.\\   $^*$fluxes are corrected for a scaling factor as described in the text (Sect. \ref{sec:Observations}). \\References: (1) this work; (2) \cite{Gasperin23}; (3) \cite{Shimwell22}; (4) \cite{Orienti06}; (5) \cite{Luo07}}

\label{tab:Fluxes}
\end{table}

\subsection{The diffuse component: A temporary disruption of the jet?}
\label{sec:LOFAR}

As mentioned above, the diffuse continuum emission on a scale of a few tens of parsec, previously seen by \citet{Luo07} and \citet{Wu13}, is confirmed by our observations.
This diffuse component was classified as a possible remnant structure by \cite{Luo07} and \cite{Wu13}. \cite{Luo07} performed observations at 1.4, 1.7, and 2.3~GHz. They derived a very steep spectral index between 1.7 and 2.3 GHz of $\alpha^{1.7}_{2.3} = -2.4\pm 1.0$.  We note that when their 1.4 and 2.3~GHz fluxes are used instead, the spectral index is $\alpha^{1.4}_{2.3} = -1.6\pm 1.0$ (see Fig. \ref{fig:SpectrumLOFAR}).
With our 2006 flux and the \cite{Luo07} 2.3~GHz flux, the spectral index  of the diffuse component is $\alpha = -1.45\pm 0.55$. When we use our corrected 2019 flux instead, the spectral index drops to $\alpha = -0.7$. Thus, although the spectral index of this component is likely to be steep (or even ultra-steep), the large errors in the available data limit the interpretation. The properties of the spectral indices are discussed in more detail in Sect. \ref{sec:Discussion}.

We attempted to learn more about the nature of this structure by making use of the information collected from LOFAR. Although the LOFAR observations cannot resolve the diffuse emission seen by the VLBI, the flux derived at 54~MHz and 150~MHz can be useful to set limits to the spectral index of this structure. In Fig. \ref{fig:SpectrumLOFAR} we add the fluxes from LOFAR-LoTSS and LOFAR-LoLSS in the spectral plot of the integrated fluxes from  \cite{Stanghellini97}. We also include the fluxes of the {\sl  c} component as derived at higher frequencies by \cite{Luo07} and by us. 

The peak at $\sim$4~GHz in the overall spectrum  of the CSO is clearly visible,  as reported by \cite{Stanghellini97}. However, these authors already remarked that the  flux at 325 MHz suggested a flattening of the spectrum  at low frequencies. Figure \ref{fig:SpectrumLOFAR} shows that the LOFAR fluxes are also located above the extrapolation of the peaked spectrum of the CSO, and thus, that the LOFAR data confirm the spectral flattening to lower frequencies. 

A possible explanation for this is that the contribution to the total flux from the diffuse emission outside of the CSO becomes the dominant component at low frequencies, where the contribution from the CSO itself is  very low (e.g.\ \citealt{Xie05}).
This is suggested by the fact that the extrapolation to lower frequencies of the  steep  spectrum of the diffuse source, as derived between 1.4 and 2.3 GHz using our and the \cite{Luo07} measurements, would result in a flux higher than that observed with LOFAR (see Fig. \ref{fig:SpectrumLOFAR}). 
This extrapolation would exceed the observed value even if we made the very conservative assumption that the entire observed flux at 150~MHz (i.e.\ 107 mJy) comes from the diffuse emission. This result should be treated with caution because of the uncertainties in the spectral indices and flux densities discussed above. However, the possibility that the remnant structure contributes to a large fraction to the low-frequency flux is further supported by the addition of the 54~MHz data, where the contribution of the CSO is not expected to be significant.    Depending on the contribution of the CSO to the flux at 150~MHz, the 54-150 MHz spectral index might even be inverted: investigation of this possibility requires a more detailed study of the continuum. This is beyond the scope of this paper. 

A flattening of the spectral index at low frequencies is often seen in radio AGN and remnants (e.g.\ \citealt{Jurlin21} and references therein), and the frequency of the break can be used to derive spectral ages of the structures.  
We attempted this for the extended region of OQ~208, aware of the numerous assumptions involved in the process. 

We first derived the  equipartition magnetic field of the relic component following \citet{brunetti97}, using 
\begin{equation}
B_{\rm eq} = \left[ C{\rm ( \delta)} \frac{L_{\nu}}{V}\nu^{(\delta -1)/2} (1 + F)    \right]^{ \frac{2}{\delta + 5}} \gamma_{\rm min}^{\frac{2(2-\delta)}{\delta+5}},
\label{beq}    
\end{equation}
\noindent where $L_{\nu}$ is the luminosity at the frequency $\nu$, and $V$ is the volume. The parameter $\delta$ is related to the spectral index as $\alpha = (1 - \delta)/2$ and to the electron energy distribution as $N(\gamma) \propto \gamma^{ - \delta}$, while $F$ represents the ratio of the energy in protons and electrons.

To estimate the magnetic field, we considered $\delta = 2.7$ and a flux density of 24 mJy at $\nu = 1.4$ GHz \citep[from][and from our 2006 observations]{Luo07}, which corresponds to $L_{1.4} = 3.5 \times 10^{23}$ W Hz$^{-1}$. 
We approximated the volume $V$ of the relic component as a prolate ellipsoid,
\begin{equation}
V = \frac{\pi}{6} \left( \frac{D_{\rm L}}{(1+z)^2}\right)^3 \theta_{\rm maj} \theta_{\rm min}^2,
\label{volume}
\end{equation}
\noindent where $D_{\rm L}$ is the luminosity distance at  redshift $z$, while $\theta_{\rm maj}$ and $\theta_{\rm min}$ are the major and minor axes, which in this case are  20 mas and 10 mas, respectively. We assumed that the volume is homogeneously filled by a pure electron-positron relativistic plasma (i.e. $F=0$ in Eq. \ref{beq}). 
From Eq. \ref{beq}, we obtained $B_{\rm eq} = 2 - 3$ mG for  $\gamma_{\rm min} = 10 - 100$. 

We estimated the radiative age $t_{\rm rad}$ from
\begin{equation}
t_{\rm rad} = 1590 \times \left( \frac{B}{(1+z) \nu_{\rm b}} \right)^{0.5} \frac{1}{B^2 + B_{\rm CMB}^2}
\label{trad}
,\end{equation}
\noindent where $t_{\rm rad}$ is in million years, and $\nu_{\rm b}$ is in gigahertz. The magnetic field $B$, in $\mu$G, is assumed to be uniform across the source, whereas adiabatic losses are neglected \citep[e.g.\,][]{murgia11}. At the redshift of the source, the cosmic microwave background (CMB) equivalent magnetic field, $B_{\rm CMB}$, is lower by some orders of magnitude than the equipartition magnetic field ($B_{\rm CMB} \sim 3.7$ $\mu$G), and its contribution can be neglected.

If in Eq. \ref{trad} we were to consider $\nu_{b} = 1.4$ GHz and $B_{\rm eq}=$ 2  - 3 mG, we would obtain $t_{\rm rad} \sim (8 - 14)\times 10^3$ yr. 
Because of the dependence on the adopted magnetic field and on the  assumed break frequency of 1.4~GHz, these values should be taken as an illustrative estimate. Nevertheless, despite the large uncertainties in the source parameters and the many assumptions, the estimated age suggests that a fast duty-cycle could have taken place in OQ~208. This scenario will need to be confirmed by dedicated observations.

\section{Discussion: The difficult life of OQ~208 }
\label{sec:Discussion}

The main result from the VLBI observations is that the \HI\ absorption that was previously detected in low-resolution WSRT observations \citep{Morganti05} is located against the weakest and smallest ($\sim$5.8 pc) lobe of the CSO OQ~208. The large profile width and the extreme optical depth of the absorption indicate gas with very high column densities of about $N_{\HI} \simeq 7.5\pm 2 \times 10^{22}$ cm$^{-2}$ for \tspin = 100 K. 

These findings  are consistent with the geometry proposed in the free-free absorption study \citep{Kameno00}. High free-free absorption has been observed against the same location (i.e.\ the W lobe of the source) and was explained by a longer path through the absorbing medium for the W lobe,  as illustrated by the cartoon in Fig. \ref{fig:Kameno}, which is taken from \citep{Kameno00}. The \HI\ data also imply that there is much more absorbing material in front of the W lobe.

The \HI\ results are also consistent with the findings from  X-ray observations,  which suggest that the radio plasma coexists with very dense cold obscuring matter and that the jet is expanding through a porous torus \citep{Sobolewska19}. The column density of the material of the Compton-thick X-ray emitter detected with $NuSTAR$ in this source is $N_{\rm H} = 10^{23} - 10^{24}$ cm$^{-2}$ \citep{Sobolewska19}.  For our assumption of \tspin = 100~K, this estimate appears to be larger than what we found in our \HI\ observations. Such situations (that might indicate that the two gas components can be located at different distances from the SMBH) 
have been seen in several previous studies (see e.g.\ \citealt{Gallimore99, Ostorero17,Moss17}). However, we note that cold atomic gas close to the SMBH that interacts with the radio jets will likely have \tspin = 1000~K or higher. In this scenario, the column densities estimated via \HI\ absorption and X-ray observations would agree with each other. 

From the \HI\ data, we estimate a volume density ranging from $n_{\rm \HI} \sim 3900$ cm$^{-3}$ (assuming a path of 5.8 pc, corresponding to the size of the W lobe) to $\sim$760 cm$^{-3}$ for the longest path (30 pc) derived by \cite{Kameno00} to explain the free-free absorption (see Sect. \ref{sec:Introduction}). These values are lower for the same path lengths than the electron densities of the ionised gas derived by \cite{Kameno00} ($6\times 10^2$ $<n_{\rm e}<7\times 10^5$ cm$^{-3}$, see also Sect. \ref{sec:Introduction}), although the broad range of electron densities allowed by their analysis partly overlaps with the \HI\ estimates. 
The densities are, however, on the higher side compared to what is typically found ($n_{\rm \HI}$ between 50 and 300 cm$^{-3}$) for the more evolved although still young radio sources observed using the VLBI techniques by \cite{Schulz18,Schulz21}. This confirms the extreme conditions in OQ~208. 

In their long-term monitoring of OQ~208, \cite{Wu13} derived not only the advance speed of the jets or the lobes, but also found sideways motions of the radio structures, providing evidence that the lobes are obstructed by the external interstellar medium. 
The broad width of the \HI\ profile against such a small parsec-background region and the blueshifted component (also previously found with the WSRT) suggest that the gas is kinematically disturbed and turbulent 
and that the radio source is in the process of expanding into a dense, clumpy medium. In this situation, a lateral expanding cocoon of gas is predicted to be present by  numerical simulations as a result of the interaction between the jet and the clouds in the surrounding medium  \citep{Mukherjee18}. Similar effects have been observed on larger scales (but still sub-kiloparsec) in a number of cases (e.g.\  \citealt{Audibert23,Murthy24,Murthy25}), in particular in sources with a low jet power. 

It is not straightforward to derive the jet power of a compact and peaked spectrum source such as OQ~208. Following the formalism of \citet{Willott99}, we found a value of  $6.5 \times 10^{42}$ \ergs\ . Although this is quite uncertain, it places OQ~208 among the low- to intermediate-power sources. This was confirmed by \citet{Wojtowicz20}, who estimated
the minimum jet power using an alternative approach (i.e. using the energy equipartition between magnetic field and radio-emitting electrons within the lobes, and using the known kinematic age  of the source). With this method, they derived a value of $3.1\times 10^{43}$ \ergs. Thus, OQ~208 shows the effect of  low- to intermediate-power newly born jets expanding in a gas-rich medium.  

We can compare our findings with the conditions predicted by the analytical solutions derived by \cite{Perucho24} about the presence and survival of kinematically disturbed \HI\ in the nuclear (parsec-scale) region of a radio AGN. \cite{Perucho24} concluded that in sources with low-power jets, the atomic neutral hydrogen can more easily survive the harsh and extreme conditions in the nuclear environment than for more powerful jets because for low-power jets, the shocks that are driven are not strong enough to fully ionise the \HI\ clouds. The jet power of OQ~208 is intermediate, but the source is embedded in gas characterised by a high density ($760 - 3900$ cm$^{-3}$), which  ensures lower post-shock temperatures  and shorter cooling times. Thus, the conditions in OQ~208 appear to be consistent with the predictions for observing \HI\ in the nuclear regions.

In OQ~208, we also see the relevance of the interplay between the radio plasma and the gas for the evolution of the radio source. \cite{Wu13} suggested that the interaction of the radio plasma with the gas-rich medium results in a slowing down of the jets to subsonic speeds. 
 \cite{Kawakatu06} and \cite{Kawakatu09} showed that CSOs can only evolve and expand when their jets can remain supersonic and that the expansion should be at least $0.3c$. Because OQ~208 is not a very powerful radio source, we also expect relatively slow jets, and therefore, they can more easily develop hydrodynamic surface instabilities  with possible losses of momentum. Relatively low values of the jet speed were derived by \cite{Wu13}, as discussed in Sect \ref{sec:Introduction}.
Because of this, the jets cannot sustain the laminar flow, a consequence of which would be flaring and dissipation. This might then result in the temporary disruption of the jet. The diffuse structure observed at about 44 pc from the CSO can be the result of such a disruption event that occurred in the recent past. The diffuse (remnant) structure is only $\sim$$10^4$ years old (see Sect. \ref{sec:LOFAR}), while the estimated age of the active CSO is 250~yr \citep{Wu13}, indicating a short interval between the halting and restarting of the activity.  Thus, the remnant and the active CSO indicate that the flow is only temporarily interrupted. However, given the dependence on the adopted magnetic field and on the  assumed break frequency of 1.4~GHz, these values should be taken as an illustrative estimate and will need to be confirmed by future observations.

Interestingly, the situation observed in OQ~208 appears similar to what was found for another young CSO, J1511+0518, which also shows a low-surface brightness diffuse component about 50 pc from the main CSO (see \citealt{Orienti08}). 
In general, the scenario suggested for OQ~208 appears to support the results of \cite{Orienti23}, who reported that a number of young CSS radio galaxies have recently restarted. This also agrees with the predictions from the simulations \citep{Shabala20} of a power-law distribution of the source ages with a large number of short-lived radio galaxies and relatively fast duty cycles. 
Thus, the case of OQ~208 shows that the reason for intermittency might be the interplay between the radio plasma and the rich medium, which makes it difficult for the radio source to expand. 

A dedicated multi-frequency VLBI study of the remnant in OQ~208 is now needed to further explore its nature. A determination of the break frequency is crucial to confirm or set tight constraints on the radiative age of this component and the duty-cycle of the radio emission.

Finally, the study of OQ~208 confirmed that \HI\ absorption can also be found in type 1 AGN, where the active nucleus should instead be  unobscured and visible according to the unified scheme for AGN. It seems possible to detect \HI\  when the jet is still at least partly embedded in the surrounding torus or the circumnuclear disc. This has also been shown in the case of the young quasar PKS~1151--34 \citep{Morganti26}. Interestingly, in this case (which could only be studied at arcsec resolution), the derived optical depth is very low, possibly due to the assumed low covering factor. This issue can only be resolved using parsec-scale observations such as those presented here. Alternatively, the much higher radio power of PKS~1151--34 could  affect the conditions of the gas around the nucleus, in particular, the \tspin\ of \HI. All this highlights the possible diversity in the properties of the gas surrounding an AGN, and that only multi-wavelength and high spatial resolution studies can give a broader picture. This variety needs to be considered in the interpretation of the results from large surveys.

\section{Conclusions}
\label{sec:Conclusions}

Our study showed that OQ~208 represents an ideal case for understanding how the interplay of radio plasma and the ISM can affect the evolution of the source as well as the kinematics of the gas, including the cold phase. Our high spatial resolution observations revealed that most of the \HI\ gas, including the blueshifted component, is concentrated in the most unexpected location, in front of the weakest radio lobe. This indicates that the jet is not only expanding in the rich medium, but also produces a bubble of expanding gas that results in the blueshifted component. Thus, the observations presented here show how important high spatial resolution is and that the gas needs to be localised. Based on this, we confirmed the presence of cold neutral hydrogen with disturbed kinematics in the parsec-scale nuclear regions of OQ~208 and also highlighted that cold gas can be present under extremely harsh conditions (consistent with the predictions of \citealt{Perucho24}).

The findings from the VLBI \HI\ observations, including the resulting high column density of the gas, further support the geometry of the absorbing structure that was proposed based on the free-free absorption and X-ray observations. This illustrates the power of detailed observations of various phases of the gas to derive a coherent picture of the gas, including the cold phase, in the nuclear regions of an AGN. 

Furthermore, the diffuse emission on a parsec scale detached from the CSO could be investigated in more detail using LOFAR with international stations to ascertain whether any emission on intermediate scales is present. In addition, deep high-frequency VLBI observations will help us to better constrain the spectral index  of the diffuse component and its nature. The derived age indicates that a fast duty-cycle, of $\sim 10^4$ yr, can characterise the stop and restart of the radio emission, suggesting that the flow is only temporarily interrupted by the interaction with the rich external medium. However, given the dependence on the adopted magnetic field and on the  assumed break frequency of 1.4~GHz, these values should be taken as an illustrative estimate.

Overall, the analysis emphasises the complementarity of multi-wavelength observations in providing a coherent picture of the distribution of the parsec-scale gas: the very high column density obtained from the \HI\ absorption observations agrees with the Compton-thick X-ray and the  free-free absorption observed at higher radio frequencies. 

In general, in the nearby Universe, sources such as OQ~208 with a high \HI\ optical depth and column density are quite rare. However, untargeted surveys such as FLASH, covering higher redshifts, already find more cases at higher redshift of young sources that are embedded at high optical depth \HI\ \citep{Yoon25} and will be able to investigate whether their occurrence increases with redshift. This might indicate an evolutionary trend in the gas properties around radio AGN. In this context, OQ~208 provides a nearby laboratory for studying the effects of the interplay of a young radio jet expanding in a rich medium in detail.

\begin{acknowledgements}

We thank the referee for a thorough review that helped improve the quality of the paper significantly. Scientific results from data presented in this publication are derived from the following EVN project codes: GS045 and GM062. The European VLBI Network is a joint facility of independent European, African, Asian, and North American radio astronomy institutes. The National Radio Astronomy Observatory is a facility of the National Science Foundation operated under cooperative agreement by Associated Universities, Inc.\\
 LOFAR is the Low Frequency Array designed and constructed by ASTRON. It has observing, data processing, and data storage facilities in several countries, which are owned by various parties (each with their own funding sources), and which are collectively operated by the LOFAR ERIC under a joint scientific policy. The LOFAR resources have benefited from the following recent major funding sources: CNRS-INSU, Observatoire de Paris and Université d’Orléans, France; BMFTR, MKW-NRW, MPG, Germany; Science Foundation Ireland (SFI), Department of Business, Enterprise and Innovation (DBEI), Ireland; NWO, The Netherlands; The Science and Technology Facilities Council, UK; Ministry of Science and Higher Education, Poland; The Istituto Nazionale di Astrofisica (INAF), Italy. This research made use of the Dutch national e- infrastructure with support of the SURF Cooperative (e-infra 180169) and the LOFAR e-infra group. The J\"ulich LOFAR Long Term Archive and the German LOFAR network are both coordinated and operated by the J\"ulich Supercomputing Centre (JSC), and computing resources on the supercomputer JUWELS at JSC were provided by the Gauss Centre for Supercomputing e.V. (grant CHTB00) through the John von Neumann Institute for Computing (NIC). This research made use of the University of Hertfordshire high-performance computing facility and the LOFAR-UK computing facility located at the University of Hertfordshire and supported by STFC [ST/P000096/1], and of the Italian LOFAR IT computing infrastructure supported and operated by INAF, and by the Physics Department of Turin university (under an agreement with Consorzio Interuniversitario per la Fisica Spaziale) at the C3S Supercomputing Centre, Italy. \\
 MO acknowledges financial support from INAF 2024 fundamental research programme ob. fun. 1.05.24.02.09.
 This paper made use of an image taken from the DESI Legacy Surveys: see full acknowledgement https://www.legacysurvey.org/acknowledgment/.
\end{acknowledgements}

{}

\begin{appendix}
\section{Optical image of Mrk~668}
\label{sec:Opt-Appendix}        

Image (r band) taken from the DESI Legacy Survey \citep{Dey19}. Two different contrasts and scales are used to highlight the various structures around Mrk~668, the host galaxy of OQ~208. The top image illustrates the presence of a tail from the centre to the south, while the bottom image shows the presence of a shell-like structure, typically a signature of an interaction or merger.

\begin{figure}[h!]
  \centering
\includegraphics[width=8.59cm]{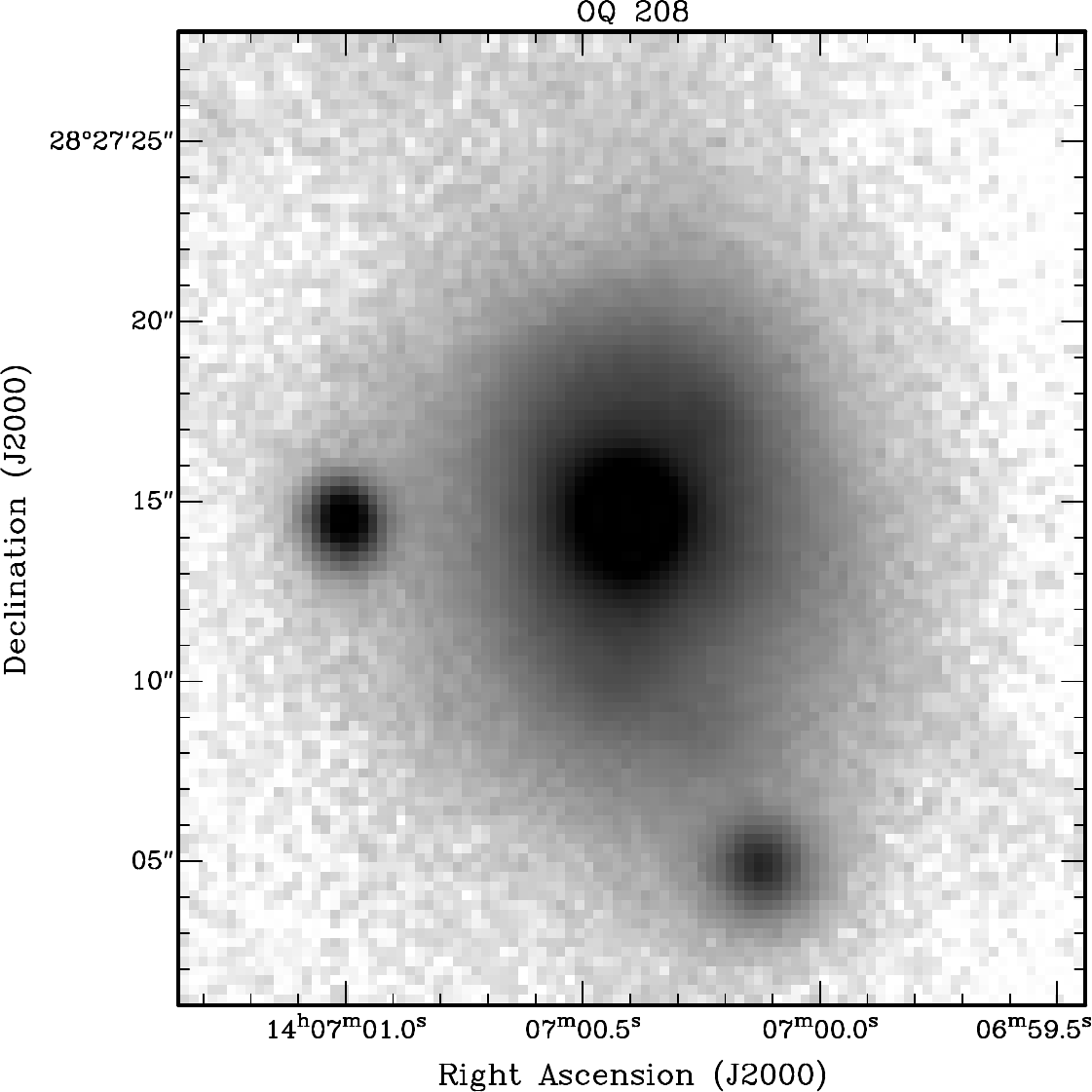}
\includegraphics[width=8.59cm]{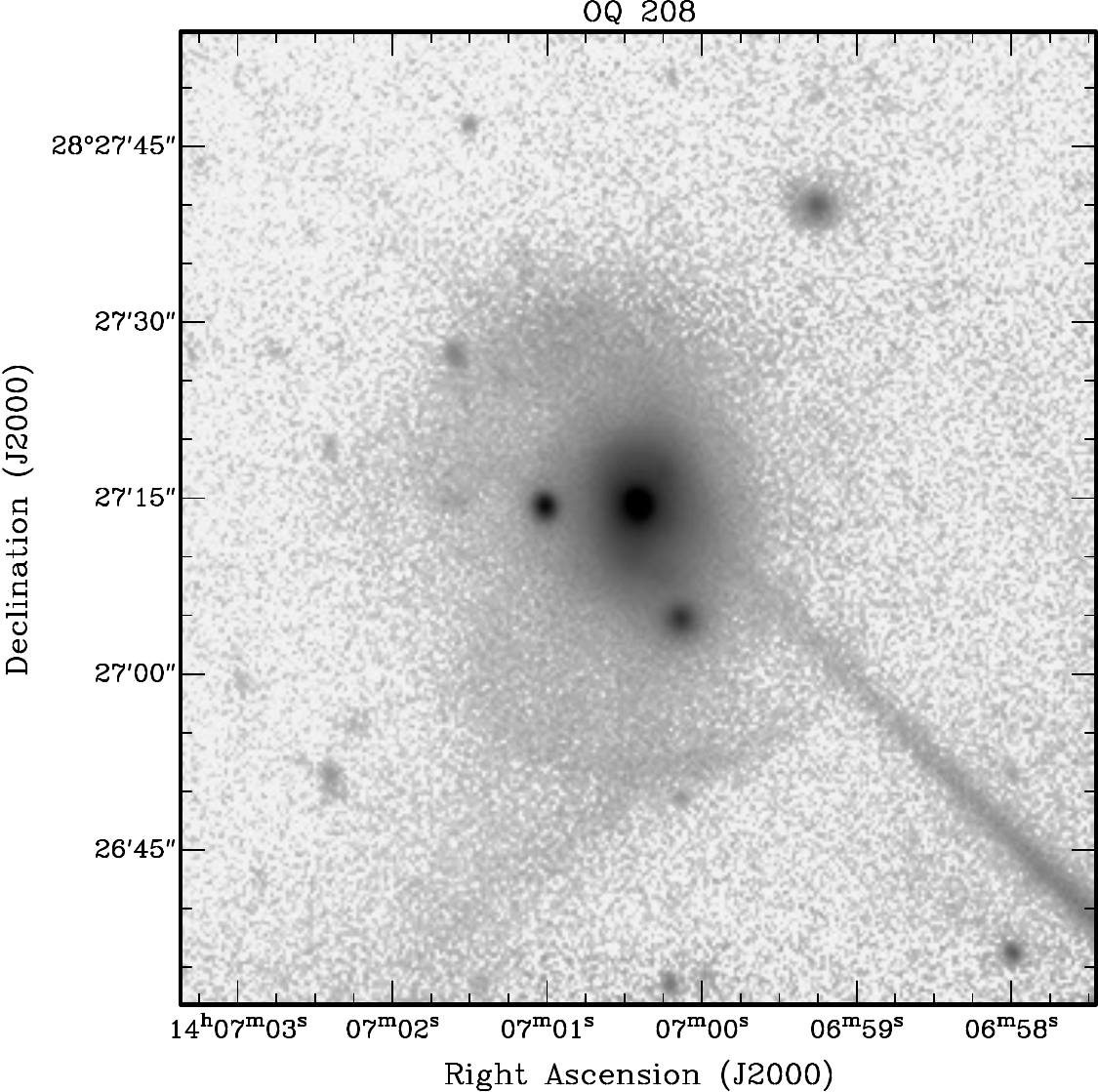}
 \caption{DESI Legacy Survey images of Mrk 668, the host galaxy of the radio source OQ 208 }
\label{fig:OpticalImage}
\end{figure}


\end{appendix} 
\end{document}